\documentclass[letter]{aa}  

\usepackage{graphicx}
\usepackage{txfonts}
\usepackage{lipsum}
\usepackage{subcaption}                                   
\usepackage{lscape}           
\usepackage{placeins}          
\usepackage{hyperref}
\usepackage{multirow}

\begin{document}

\title{Connecting the dots: evolution of radio emission from little to local red dots}

\titlerunning{Evolution of radio emission from LRDs to LoRDs}
\authorrunning{K. Perger et al.}

    \author{Krisztina~Perger\inst{1},
    Judit~Fogasy\inst{1},
    S\'andor~Frey\inst{1,2},
    \and
    Krisztina~\'E.~Gab\'anyi\inst{2,3,1}
    }

\institute{Konkoly Observatory, HUN-REN Research Centre for Astronomy and Earth Sciences, MTA Centre of Excellence, Konkoly Thege Mikl\'{o}s \'{u}t 15-17, 1121 Budapest, Hungary\\
\email{perger.krisztina@csfk.org}
    \and
Department of Astronomy, Institute of Physics and Astronomy, ELTE E\"otv\"os Lor\'and University, P\'azm\'any P\'eter s\'et\'any 1/A, 1117 Budapest, Hungary
    \and
HUN-REN–ELTE Extragalactic Astrophysics Research Group, ELTE E\"otv\"os Lor\'and University, P\'azm\'any P\'eter s\'et\'any 1/A, 1117 Budapest, Hungary}

\date{Received xxxxxxx xx, 20XX}

\abstract
{Little red dots (LRDs) discovered by the James Webb Space Telescope (JWST) are active galactic nuclei-like objects only found to be present in the early Universe. They exhibit peculiar characteristics, including a V-shaped spectral energy distribution and the total lack of radio emission. A quest for  finding LRD-analogue objects in the more local Universe is on the rise.}  
{To test the compatibility of the recently proposed analogue candidates, the local red dots (LoRDs) with the JWST LRDs, we investigate the radio properties of this large sample of lower-redshift objects, and discuss  the implications of the  differences between the two groups.} 
{After collecting the radio counterparts of LoRDs from  various radio sky surveys between $76$~MHz and $3$~GHz, we  analysed the radio continuum spectra of sources with multiple radio associations. Based on the spectra, the expected levels of flux densities were determined for redshifts corresponding to those of LRDs.}
{The radio spectra of LoRDs are generally flat, in agreement with being dominated by active galactic nucleus cores. The LoRD population, if placed at cosmological distances comparable to those of the JWST LRDs, would exhibit observed flux densities in the orders of magnitude of $10-100\,\mu$Jy.}
{The expected levels of radio emission at higher redshifts indicate that the detection of LoRDs would be possible both in noise-reduced stacked images and sensitive targeted observations of individual sources,  in contrast to the radio non-detection of LRDs down to sub-$\mu$Jy levels. This finding suggests two possible scenarios: either the local and high-redshift red sources represent intrinsically different classes of astrophysical objects, or they share a common physical nature, but the radio emission of the LRD population has undergone substantial evolution over a timescale of $3-10$~Gyr.} 

\keywords{ methods: data analysis -- galaxies: active -- galaxies: high-redshift -- galaxies: evolution}

\maketitle
\nolinenumbers

\section{Introduction}
Little red dots \citep[LRDs,][]{2023ApJ...952..142F,2023Natur.616..266L,2024ApJ...963..128B,2024ApJ...964...39G,2024ApJ...963..129M,2025ApJ...986..126K,2025ApJ...978...92L} are a group of recently discovered astrophysical objects, identified in James Webb Space Telescope (JWST) data. Closer examination of their distinctive properties suggested that they represent a previously unrecognized population of high-redshift sources.  Their compact sizes, extremely red rest-frame optical colours and V-shaped continua with prominent broad Balmer features in their spectra \citep{2023ApJ...954L...4K,2024ApJ...964...39G,2024ApJ...963..129M,2025A&A...702A..57H} imply a connection to active galactic nuclei (AGN). However, unlike AGN, LRDs do not show significant AGN-like excess emission in either the X-ray, mid-infrared, far-infrared, submillimetre, or radio wavebands, neither as individual objects, nor as a population based on image stacking analyses \citep{2024ApJ...969L..18A,2024ApJ...968...34W,2024ApJ...974L..26Y,2024ApJ...975L...4C,2025ApJ...991...37A,2025ApJ...986..126K,2025A&A...693L...2P,2026A&A...706A.372M}.  Despite this, recent stacking studies using the JWST Near-Infrared Camera and Mid-Infrared Instrument, as well as the Atacama Large Millimeter/submillimeter Array data report on a non-negligible, AGN-driven hot dust content \citep{2025A&A...704A.313D,2026ApJ..1012..226P}.

The number density  of LRDs at high redshifts is largely independent of redshift $z$ \citep{2024ApJ...977L..13B,2024ApJ...964...39G,2024ApJ...963..129M}, and is comparable to that of `regular' galaxies at similar redshifts \citep{2013MNRAS.429.2098W,2015ApJ...803...34B,2020MNRAS.493.2059B,2023A&A...672A..71M,2025A&A...698A.103B,2025ApJ...978...89H,2025ApJ...985...80R}. However, it rapidly declines below $z\sim4$ \citep{2025ApJ...986..126K,2026ApJ..1000...59M}.

The sudden `disappearance' of this unique population thus boosted the search for their lower-redshift equivalents. Individual cases and small groups of galaxies and quasars were considered as local analogues for LRDs  \citep[e.g.][]{
2026A&A...715L...3A,2026A&A...709L..11D,2026MNRAS.545f2235J,2026AAS...24726205M,2026ApJ..1009..217R}. Recently, an extensive list of low-redshift LRD-analogue candidates, identified in the $16$th data release of the Sloan Digital Sky Survey Quasar Catalogue \citep{2020ApJS..250....8L}, was reported. Coined as local red dots \citep[LoRDs,][]{2026ApJ..1009..220C}, the $1295$ objects in the sample show similar rest-frame optical properties to their  suspected high-redshift cousins, with a small subset ($224$) even exhibiting the characteristic V-shaped continua, making LoRDs a promising group of low-redshift LRD-analogues.

With the aim of connecting the little and local red dots, we investigated the relationship of the two populations by analysing their radio properties, with respect to detection, non-detection, and possible cosmological evolution.

Throughout the paper, we applied a standard flat Lambda cold dark matter ($\Lambda$CDM) cosmological model with $H_0 = 70$~km~s$^{-1}$~Mpc$^{-1}$, $\Omega_\mathrm{M}=0.3$, and $\Omega_\Lambda=0.7$.

\section{Analysis}
To examine the connection between the high-redshift LRDs and their proposed analogues, the LoRDs, we cross-matched  this sample of local AGN   \citep[defined by][]{2026ApJ..1009..220C} with catalogues from various radio sky surveys. We searched for counterparts in the catalogues of the  GaLactic and Extragalactic All-sky Murchison Widefield Array eXtended survey \citep[GLEAM-X,][]{2024PASA...41...54R}, the Low-Frequency Array Two-metre Sky Survey \citep[LoTSS,][]{2022A&A...659A...1S}, the Rapid ASKAP Continuum Survey \citep[RACS,][]{2021PASA...38...58H,2024PASA...41....3D,2025PASA...42...38D}, the Faint Images of the Radio Sky at Twenty-Centimeters \citep[FIRST,][]{1997ApJ...475..479W,2015ApJ...801...26H} survey,  and the VLA Sky Survey \citep[VLASS,][]{2020RNAAS...4..175G,2021ApJS..255...30G,10.1117/12.3105474}. The search radii and the number of the radio counterparts in each survey are listed in Table~\ref{tab:radiodet}.

\begin{table}[b]
    \centering    \caption{Properties of radio cross-matches of LoRDS}
    \begin{tabular}{cccc}\hline \hline
    Survey & Frequency & Search radius & No\\\hline
    GLEAM-X & $76-227$ MHz & 10\arcsec& 16 \\
    LoTSS & $144$ MHz & $5\arcsec$ & 185\\
    RACS & $0.888-1.7$~GHz & $5\arcsec$ & 113\\
    FIRST & $1.4$ GHz & $1\farcs5$ & 123 \\
    VLASS & $3$ GHz& $1\farcs5$ & 120 \\\hline\hline
    \end{tabular}
    \label{tab:radiodet}
\end{table}

To investigate the spectral properties, we constructed the radio spectra for all LoRDs with detections in at least two different frequency bands, which yielded $131$ objects in total. The individual spectra were then fitted with a single power-law model in the $\log \nu-\log S_\nu$ plane  (where $\nu$ is the observing frequency and $S_\nu$ the flux density), and spectral indices ($\alpha$; following the  $S_\nu \propto \nu^\alpha$ convention) were determined for these $131$ objects.

To estimate the level of flux densities that would be observed if the local sources were placed at the cosmological distances of LRDs ($z_\mathrm{LRD}$), we first calculated the  rest-frame 3-GHz radio powers of the $131$ radio-LoRDs with known spectral indices, following the equation of 
\begin{equation}
P_\mathrm{3GHz}=4\pi\,D_\mathrm{L}^2\,S_\mathrm{3GHz}\,\nu\,(1+z_\mathrm{LoRD})^{-\alpha-1},
\end{equation}
where $D_\mathrm{L}$ is the luminosity distance at the redshift $z_\mathrm{LoRD}$ and $S_\mathrm{3GHz}$ the flux density observed at $3$~GHz. To maximise the available data points for the subsequent analysis, in cases when  a given source did not have a VLASS observation, radio powers were calculated using flux densities extrapolated from the lower-frequency spectral points,  assuming a power-law spectrum and considering the determined spectral indices. 

Radio power values of the individual objects were then used to determine the expected values of the $3$-GHz flux densities in the observer's frame ($S_\mathrm{3GHz,exp}$) for four redshift values, $z_\mathrm{LRD}=2.4, 5.4,8.4$, and $10.4$, selected uniformly from  the full redshift range of LRDs. To characterise the population as a whole, median flux density values were also estimated for the redshift range of $2.4\le z_\mathrm{LRD}\le10.4$, i.e. the widest range of LRD redshifts  found in the sample drawn from the literature and analysed in \cite{2025A&A...693L...2P}. The expected distribution and median values of the  $1.4$-GHz flux densities ($S_\mathrm{1.4GHz,exp}$) in the observer's frame were calculated in a similar manner for the same $z_\mathrm{LRD}$ range.

\section{Results}

\begin{figure}
    \centering
    \includegraphics[width=.95\linewidth]{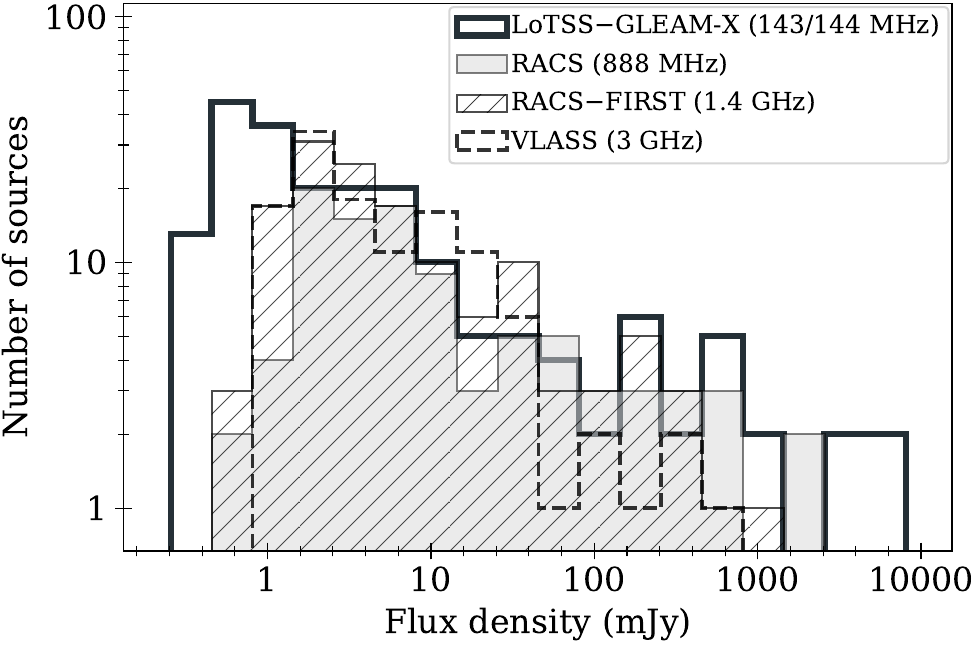}
    \caption{Flux density distribution of the $271$  LoRDs detected in at least one radio survey.}
    \label{fig:radiodet}
\end{figure}

Out of the $1295$ LoRDs, a total of $271$ have been detected in at least one of the listed radio surveys. Of these radio-associated sources, $88$ show a V-shaped continuum.  From the $131$ objects detected in two or more wavebands, $47$ are characterised with V-shaped continua. The flux density distribution  of the $271$ LoRDs in the different surveys is shown in Fig.~\ref{fig:radiodet}. Flux densities vary between $256~\mu$Jy and $7.4$~Jy, and have a median value of $S_\mathrm{med}=7$~mJy ($\sigma_S=372$~mJy). 
In the radio-detected subsample, $9$ objects were also found to have high-resolution very long baseline interferometry (VLBI) observations available, having counterparts in the Radio Fundamental Catalog \citep[RFC,][]{2025ApJS..276...38P}. Out of these, one source is in the V-shaped subset. The correlated $5$- and $8$-GHz VLBI flux densities vary in the range of $10-100$~mJy. The pc-scale radio morphologies of these RFC sources are diverse, with five of them having a single compact component, and the rest showing either a double (core--jet) structure or an extended, multi-component jet.

\begin{figure}
    \centering
    \includegraphics[width=0.95\linewidth]{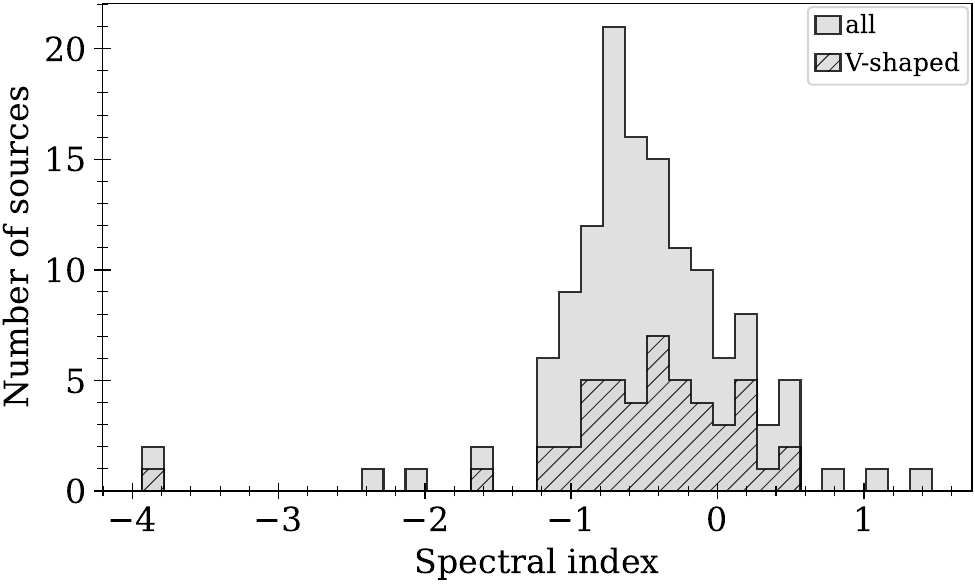}
    \caption{Spectral index distribution for $131$ of the radio-detected LoRDs.}
    \label{fig:spechist}
\end{figure}

Considering a power-law spectrum, the spectral indices of the $131$ LoRDs  have a wide range ($-1.0 \le \alpha \le 0$, see Fig.~\ref{fig:spechist}), with their median value ($-0.43$) being relatively flat, having a standard deviation of $\sigma_\alpha=0.72$.  The median value and the standard deviation for the  47-element subsample showing V-shaped continua are $\alpha_\mathrm{med,v}=-0.34$ and $\sigma_{\alpha,\mathrm{v}}=0.79$, respectively.  We note that the spectral indices of $\sim15\,000$ local AGN, selected from the  Million Quasar Catalog \citep[Milliquas,][]{2023OJAp....6E..49F} within the redshift and power range of the LoRD sample, have a slightly steeper median value ($\alpha_\mathrm{med,AGN}=-0.50$, $\sigma_{\alpha,\mathrm{AGN}}=0.74$), but show no statistically significant difference.

The $3$-GHz radio powers of the sample are in the range of $3.0\cdot10^{23}$~W~Hz~$^{-1}$ $\le P_\mathrm{3GHz}\le 1.3\cdot10^{27}$~W~Hz~$^{-1}$, with a median value of $P_\mathrm{3GHz,med}=4.0\cdot10^{24}$~W~Hz~$^{-1}$ for both the full sample and the V-shaped subsample. The monochromatic radio powers at $1.4$~GHz were found to be in the same orders of magnitude, spanning the range $2.7\cdot10^{23}$~W~Hz~$^{-1}$ $\le P_\mathrm{1.4GHz}\le 2.6\cdot10^{27}$~W~Hz~$^{-1}$, with the same median $P_\mathrm{1.4GHz,med}=4.0\cdot10^{24}$~W~Hz~$^{-1}$ as at $3$~GHz.

\begin{figure}
    \centering
    \includegraphics[width=0.95\linewidth]{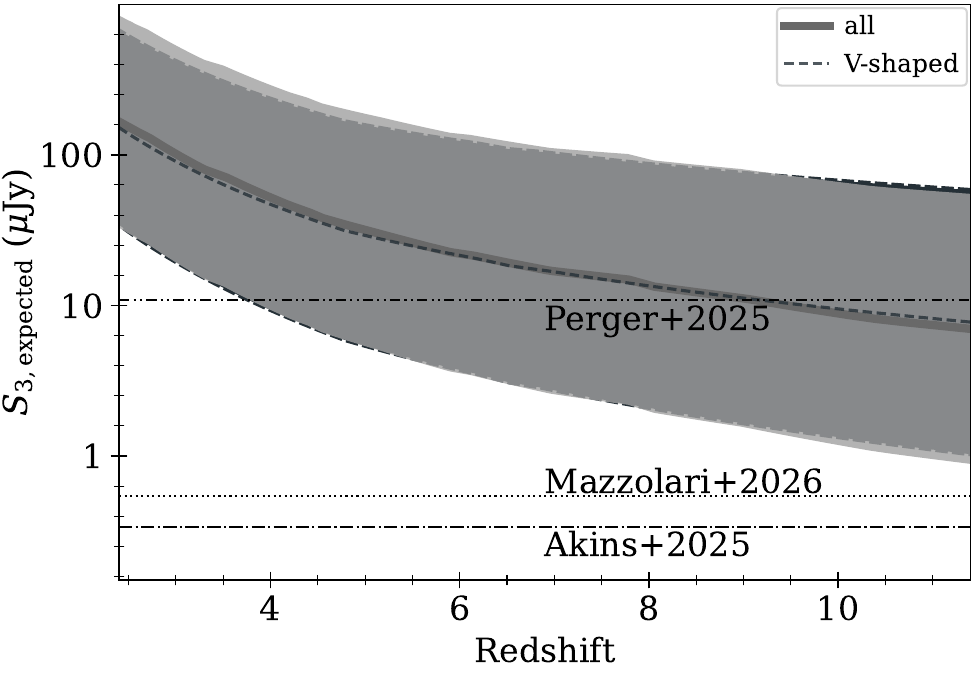}
    \caption{Expected 3-GHz median flux densities of LoRDs  if placed at LRD redshifts.  The light and dark shaded areas indicate the standard deviation of expected flux densities as a function of redshift. Horizontal lines mark the sensitivity limits in various image-stacking studies of LRDs \citep{2025ApJ...991...37A,2025A&A...693L...2P,2026A&A...706A.372M}.}
    \label{fig:expectedFD}
\end{figure}

\section{Discussion}

\subsection{Radio powers}
 The calculated radio powers for LoRDs are comparable to values found for other local red dot analogue candidates \citep[e.g.][]{2026A&A...715L...3A}.

The estimated values for the LoRD sample exceed both those found for galaxies with supernova-related radio emission \citep[$\sim10^{21-22}$~W~Hz~$^{-1}$,][]{2000ApJ...530..704K,2011A&A...526A..74M,2012MNRAS.423.1325A,2026Univ...12....4K} and the AGN--starburst threshold \citep[$\sim10^{23}$~W~Hz~$^{-1}$,][]{2012MNRAS.423.1325A,2013ApJ...768...37C,2016A&ARv..24...10T,2018MNRAS.474.4133H}. They are in the same order of magnitude as found for low-luminosity radio-loud AGN \citep[e.g.][]{2005MNRAS.362...25B,2013MNRAS.433.2647S,2016MNRAS.455.2731R,2026MNRAS.552g1408H}. In addition, $\sim40\%$ of the objects in the LoRD sample have radio powers exceeding the threshold separating the radio-quiet and radio-loud (RL) AGN populations \citep[$\sim10^{24}$~W~Hz~$^{-1}$,][]{2002AJ....124.2364I,2016A&ARv..24...13P,2025ApJS..281...22Z}.

The median values of the LoRD radio powers are somewhat larger than the upper limits found for LRDs in \citet[][]{2025A&A...693L...2P}, $P_\mathrm{med}< (2-3) \cdot10^{24}$~W~Hz~$^{-1}$, at both $1.4$ and $3$~GHz, and are orders of magnitude higher than found in deep-field stacking analyses \citep{2025ApJ...991...37A,2026A&A...706A.372M}. In the latter studies, the characteristic power upper limits are $\sim 10^{(21-23)}$~W~Hz~$^{-1}$ in the redshift range $2.4 \le z \le 11.4$.

\begin{table}
    \centering
\caption{The number of LoRDs expected to be detected with SNR$\ge6$ in various surveys, if placed at redshifts 2.4, 5.4, 8.4, and 11.4.}\label{tab:detnumber}
    \begin{tabular}{cccccc}\hline\hline
 \multirow{2}{*}{Survey}& Expected &\multicolumn{4}{c}{Redshift}\\
   & detection &	2.4	&	5.4	&	8.4	&	11.4	\\\hline
\multirow{2}{*}{VLASS}&
number	&	33	&	14	&	7	&	6	\\
& per cent	&	3	&	1	&	0.5	&	0.5	\\\hline
\multirow{2}{*}{VLA--COSMOS}	&
number	&	126	&	94	&	60	&	49	\\
&per cent	&	10	&	7	&	5	&	4	\\\hline
\multirow{2}{*}{FIRST}	&	
number	&	20	&	7	&	2	&	2	\\
&per cent	&	2	&	0.5	&	0.2	&	0.2	\\\hline
\multirow{2}{*}{MIGHTEE}&
number	&	29	&	104	&	74	&	58	\\
&per cent	&	10	&	8	&	6	&	4	\\
\hline\hline
    \end{tabular}
\end{table}

\subsection{Expected flux densities}
 If placed to typical LRD redshifts, the expected (estimated) median (i.e. characteristic) values for the $3$-GHz flux densities in the observer's frame are in the range $7-166~\mu$Jy for the full sample  of LoRDs having measured radio spectral indices, and $\sim8-150~\mu$Jy for the subsample with V-shaped continua, depending on the redshift  within the range of $2.4\le z\le11.4$ (Fig.~\ref{fig:expectedFD}). Similarly, at $1.4$~GHz, the expected median flux densities  fall in the range $10-200~\mu$Jy for the full sample, and $\sim10-230~\mu$Jy for the LoRD subsample with V-shaped continua. 

Considering the upper limits on non-detection in the image stacking analyses \citep{2025ApJ...991...37A,2025A&A...693L...2P,2026A&A...706A.372M}, we would expect to detect these ` highly-redshifted' LoRDs in the median stacked images (see their sensitivity limits in Fig.~\ref{fig:expectedFD}), finding an underlying sub-mJy emission similar to `regular' high-redshift  radio-weak AGN \citep{2019MNRAS.490.2542P,2024MNRAS.527.3436P}.

Moreover, examining the expected values of flux densities determined for the individual objects for various redshifts (see Figs.~\ref{fig:lordTolrdFD} and \ref{fig:lordTolrdFDL} in Appendix~\ref{sec:appendixFD}),  the majority of LoRDs placed at the highest redshift ($z\sim11.4$) would have radio emission  with flux densities between $\sim10-20~\mu$Jy at both $1.4$ and $3$~GHz.

\subsection{Expected detection rates}

 We estimated the number of LoRDs expected to be detected in $3$- and $1.4$-GHz radio surveys, in case they were placed to LRD redshifts. The results are detailed in Table~\ref{tab:detnumber}.
Considering the $3$-GHz flux density values expected at various selected high redshifts (2.4, 5.4, 8.4, and 11.4), $6-33$ of the $1295$ objects would be detected with $\mathrm{SNR} \ge 6$ in the single-epoch images of VLASS ($1\sigma$ rms noise $120~\mu$Jy\,beam$^{-1}$), corresponding to $0.5-3$ per cent of the objects at the respective redshifts. Consecutively, in the deep-field $3$-GHz VLA--COSMOS survey  \citep{2017A&A...602A...1S}, depending on the redshift regime, $49-126$ sources ($4-10$ per cent) would surpass the $6\sigma$ ($\sim14~\mu$Jy~beam$^{-1}$) detection threshold.

At 1.4~GHz, $2-20$ LoRDs placed to high redshifts ($0.2-2$ per cent) would be found above the $\sim 1$-mJy detection limit of FIRST,  and $58-129$  ($4-10$ per cent) would be above a $6\sigma$ rms threshold ($\sim10~\mu$Jy\,beam$^{-1}$) in the deep-field images from the MeerKAT International Gigahertz Tiered Extragalactic Explorations \citep[MIGHTEE,][]{2016mks..confE...6J,2022MNRAS.509.2150H} survey.

\subsection{Statistical similarity of the different subsets}

To test whether the overall radio properties are statistically different for objects in the LoRD sample with V-shaped, non-V-shaped, and unknown-type continua, we performed Mann--Whitney \citep[MW,][]{Mann1947-kk} and Kolmogorov--Smirnov \citep[KS,][]{kolmogorov1933sulla,smirnov1939estimation} tests on the distributions of the spectral indices and radio powers of said subsamples. Out of the 131 objects with radio detections at least at two different frequencies, 47 and 37 have V-shaped and non-V-shaped continua, respectively. For 47 other objects, no additional information is given on the shape of their continuum. We compared the three different groups in pairs. The MW test resulted in $U$ values between $730-976$, with $p$ values of $0.21-0.95$ for the various pairings, while the KS text resulted in $D$ values between $0.10-0.21$ and $p$ values between $0.24-0.95$. Both tests confirmed that, based on the radio properties, the three subgroups have similar distributions and come from the same population. Therefore, general conclusions can be drawn from the fact that no statistically significant difference was found between the radio properties of the V-shaped subsample and the general sample.

\section{Conclusions}
 The statistical properties of the undivided sample and V-shaped subset imply that the radio emission originates from the same physical processes (i.e. AGN activity), and that the whole sample can be regarded as a quasi-homogeneous population when drawing conclusions based on their radio properties.  

Consequently, assuming a physical evolutionary link between the local and little red dots, we would expect radio emission at the predicted flux density levels to be detectable in approximately $1-10$ per cent of the high-redshift population, both in stacked radio images with substantially reduced noise levels and in individual detections, particularly in deep-field radio surveys.  The radio non-detection of LRDs can be explained by the emission being suppressed via free-free (self-)absorption in ionised gas envelopes surrounding the accreting black hole \citep[e.g.][]{2025MNRAS.544.3407K,2026Natur.649..574R,2026arXiv260920913T} or through inverse Compton losses against the cosmic microwave background \citep[e.g.][]{2015MNRAS.452.3457G,2017MNRAS.468..109W}.

Based on the expected level of flux densities of LoRDs  placed at high redshifts, and the non-detection of LRDs down to the $3\sigma$ level of $\sim0.3~\mu$Jy, the following conclusions can be drawn:
\begin{itemize}
\item either LoRDs and LRDs are not analogous sources, thus the non-detection of the latter in the radio wavebands does not contradict to the estimated flux density levels for the former,
\item or LoRDs are true lower-redshift analogues of LRDs, but there has been a significant evolution of their radio emission properties over the cosmological time span of $\sim3-10$~Gyr.
\end{itemize}

\begin{acknowledgements}
The work of KP was supported by the J\'anos Bolyai Research Scholarship of the Hungarian Academy of Sciences. This research was funded by the Hungarian National Research, Development and Innovation Office (NKFIH), grant number OTKA PD146947.  K\'EG acknowledges the support of the NKFIH research grant 2026-4.1.1-MISSZI\'OK-2026-00005.
\end{acknowledgements}

\bibliographystyle{aa.bst}
\bibliography{lords.bib}

\clearpage
\onecolumn
\appendix
\section{Distribution of the flux densities of highly-redshifted LoRDs}\label{sec:appendixFD}

\begin{figure*}[h!]
    \centering
    \includegraphics[width=0.46\linewidth]{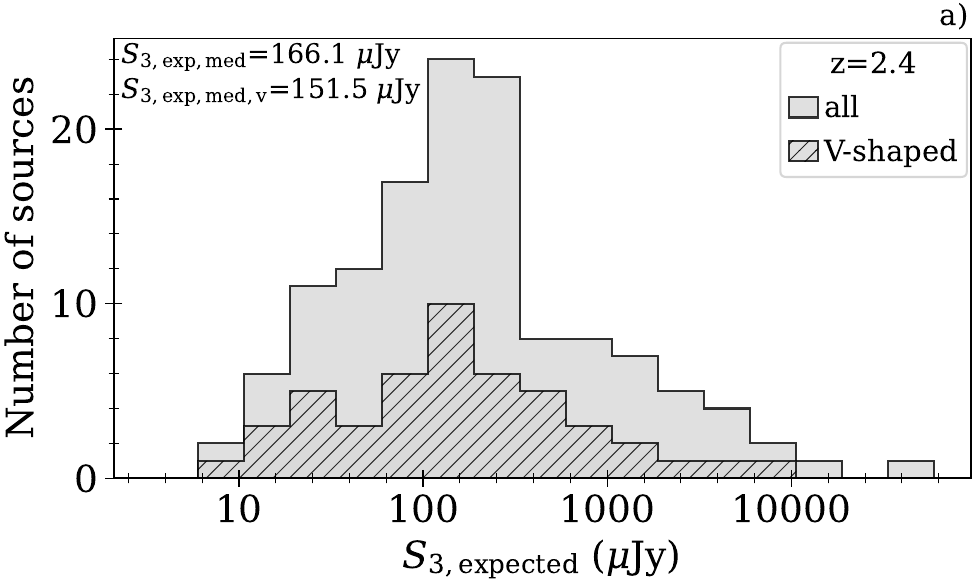}
    \includegraphics[width=0.46\linewidth]{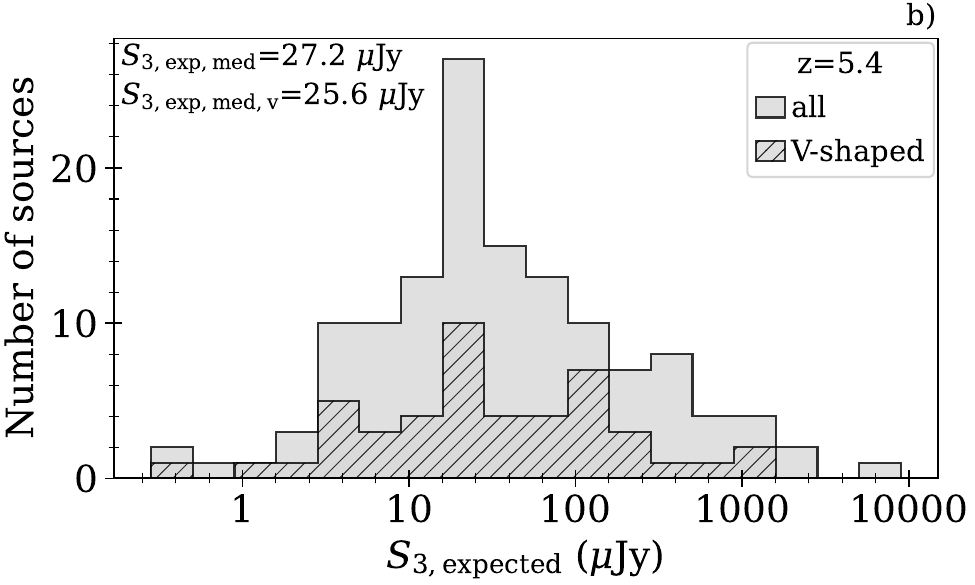}
    \includegraphics[width=0.46\linewidth]{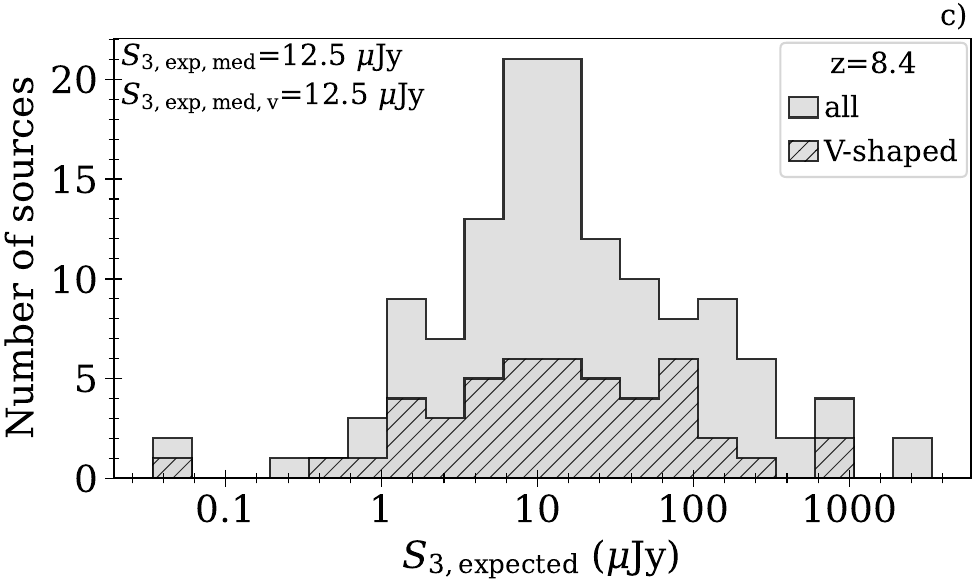}
    \includegraphics[width=0.46\linewidth]{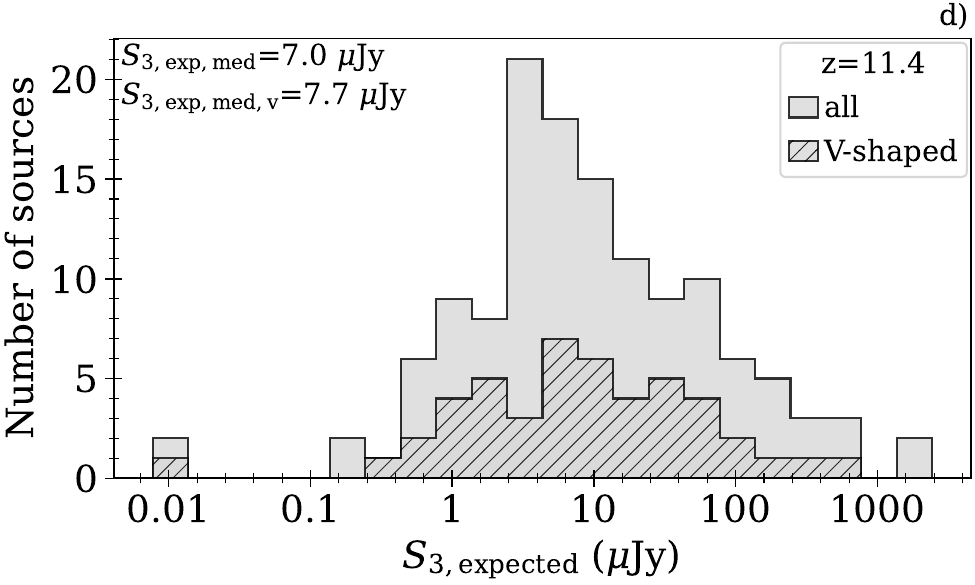}

    \caption{Distribution of the `expected' 3-GHz flux densities of $131$ radio-detected LoRDs at various LRD redshifts. } 
    \label{fig:lordTolrdFD}
\end{figure*}

\begin{figure*}[h!]
    \centering
    \includegraphics[width=0.46\linewidth]{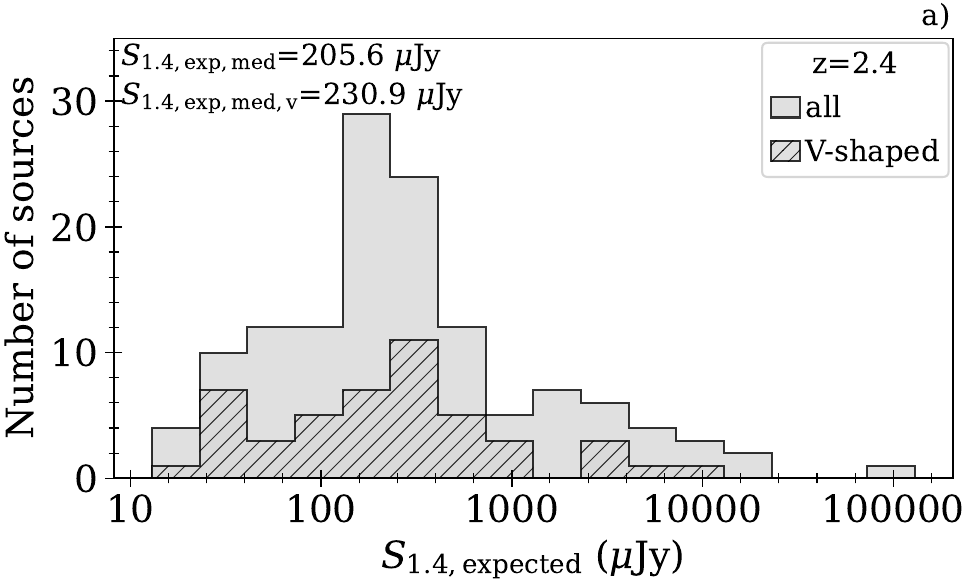}
    \includegraphics[width=0.46\linewidth]{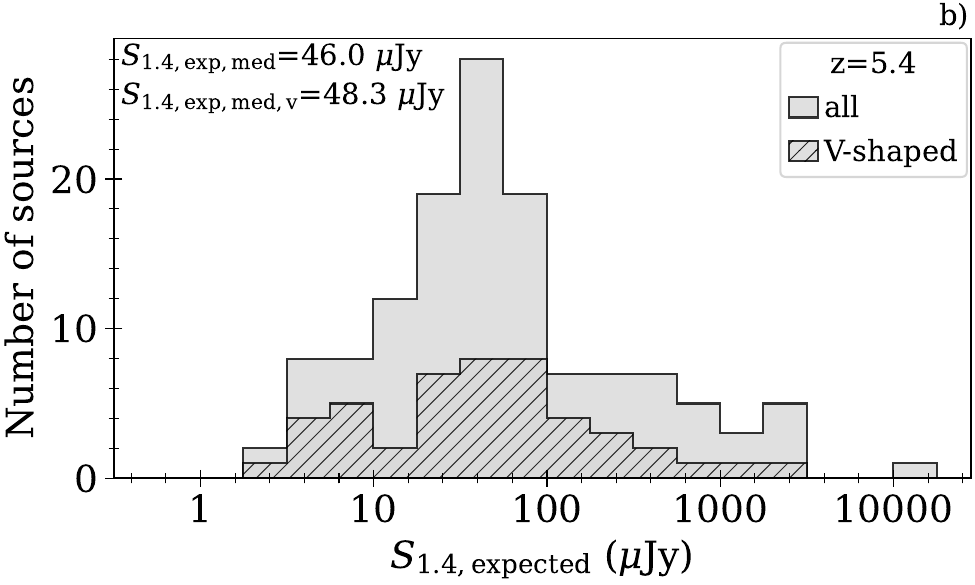}
    \includegraphics[width=0.46\linewidth]{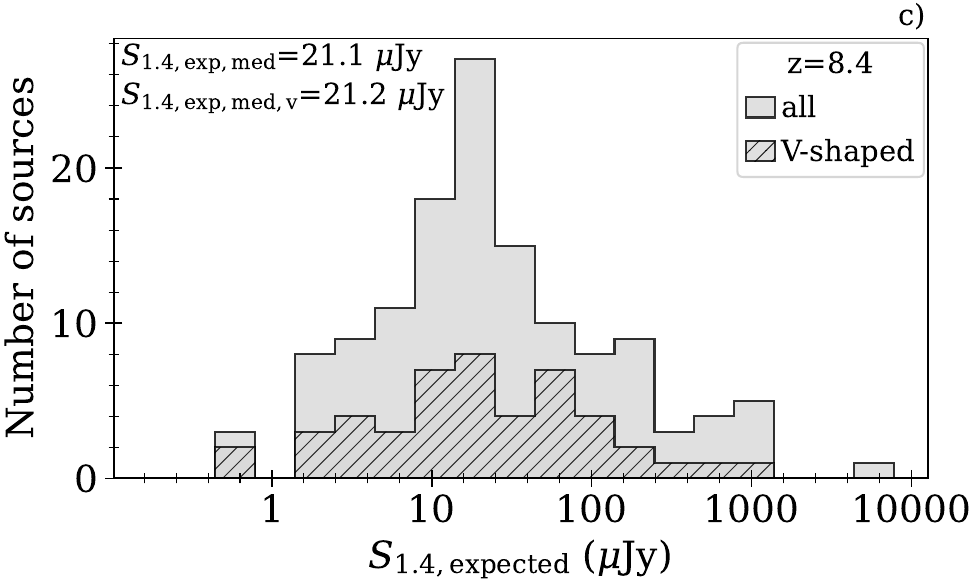}
    \includegraphics[width=0.46\linewidth]{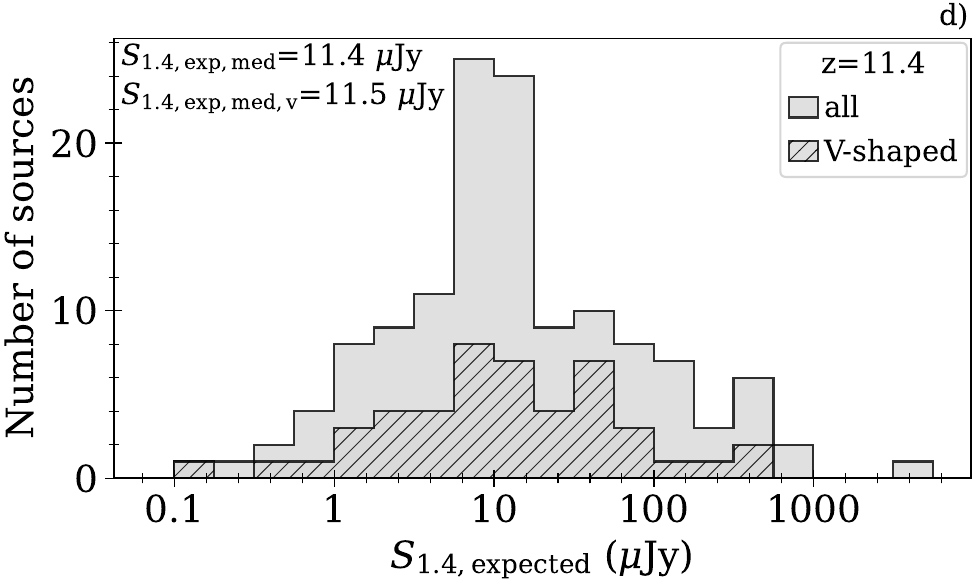}

    \caption{Distribution of the `expected' 1.4-GHz flux densities of $131$ radio-detected LoRDs at various LRD redshifts.}
    \label{fig:lordTolrdFDL}
\end{figure*}

In Figs.~\ref{fig:lordTolrdFD} and \ref{fig:lordTolrdFDL}, the distributions of the expected $3$- and $1.4$-GHz flux densities in the observer's frame are shown at four redshifts. Those values were selected evenly from within the full redshift range of LRDs ($2.4\le z\le 11.4$).

\end{document}